# 4D cine Fourier ptycho-tomography recovers gigavoxel volumes at camera framerates

Qianhao Zhao[1,†], Zhixuan Hong[1,†,*], Zhongtian Zheng[1,†], Qiong Ma[1], Zikun Ma[1], Zhenyu Dong[2], Nadia Upah[3], Daniel Gage[3], Ruihai Wang[1], Bin Feng[1], Maria G. Gervasi[4], Qian Wu[5], Mary Lipton[6], Christopher Anderton[6], Arunima Bhattacharjee[6,*], David Brady[7], Changhuei Yang[2], and Guoan Zheng[1,*]

[1]Department of Biomedical Engineering, University of Connecticut, Storrs, CT 06269, USA
[2]Department of Electrical Engineering, California Institute of Technology, Pasadena, CA 91125, USA
[3]Department of Molecular and Cell Biology, University of Connecticut, Storrs, CT 06269, USA
[4]Department of Animal Science, University of Connecticut, Storrs, CT 06269, USA
[5]Department of Pathology and Laboratory Medicine, UConn Health, Farmington, CT 06030, USA
[6]Integrated Discovery Sciences Directorate, Pacific Northwest National Laboratory, Richland, WA 99354, USA
[7]Wyant College of Optical Sciences, University of Arizona, Tucson, AZ 85721, USA
[†]These authors contributed equally to this work
*Email: zhixuan.hong@uconn.edu, arunimab@pnnl.gov, guoan.zheng@uconn.edu

**Abstract:** Volumetric imaging typically assembles a volume from sequential measurements, and the specimen has to hold still throughout the scan. Here we present cine Fourier ptycho-tomography (cFPT), which recovers gigavoxel refractive-index volumes of living specimens at camera framerates. In cFPT, angle-varied illumination yields one intensity image per angle, and each image records the dynamic at one time point. We model the evolving volumes as dynamic 3D primitives whose positions and shapes vary over time. This representation replaces billions of unknown voxel values by millions of primitive parameters, turning an underdetermined problem into a well-constrained one. It also restores low-spatial-frequency components that conventional voxel-based reconstruction misses. Our exact-phase scattering model gives each slice its exact phase delay at every angle, instead of the usual Born or Rytov approximation. The joint fit over all frames exploits the temporal correlation of specimen dynamics, so each snapshot yields a full volume. We demonstrate cFPT on freely-moving nematodes, bacteriophage-host interactions, dividing embryos, lipid metabolism in yeast, and bacterial biofilms. With cFPT, living specimens no longer have to hold still for volumetric imaging. Each camera frame yields a gigavoxel volume, and the sequence forms a 4D movie.

## Introduction

A detector records at most two dimensions at a time, so a volume has to be built up from many measurements. Confocal microscopy scans a focal spot through the specimen point by point[1]. Light-sheet microscopy steps a plane of light through the volume[2]. Computed tomography (CT) and diffraction tomography record one view per illumination angle[3-8]. Magnetic resonance imaging (MRI) fills the Fourier space of the object line by line. In each case, a single measurement records only a small portion of the volume, and the specimen is assumed to stay unchanged until the scan is complete. The time resolution is therefore not the exposure of one measurement but the duration of the entire scan. Sample motion or deformation during one volumetric scan often corrupts the reconstruction.

The static assumption overlooks the temporal correlation of the successive frames of a dynamic specimen. The same organs, cells and granules often persist from one frame to the next, moving and changing only slightly in between. If the specimen is described as one object evolving in time, measurements made at different moments no longer conflict[9-15]. Each measurement constrains the object at its own time point, while the measurements adjacent in time supply the views that it lacks.

Here we present cine Fourier ptycho-tomography (cFPT), which recovers gigavoxel refractive-index volumes of living specimens at camera framerates. The word ‘cine’ comes from cinematography. Medical imaging has adopted it for acquisitions that treat time as a dimension of the object. Cine CT and cine MRI are the best-known examples. Their reconstructions fit all time points jointly, as a single object correlated in space and time[16-19]. Their success rests on measurements that are linear in the object, and on motion that is periodic or of low rank.

cFPT brings the ‘cinematography’ concept to Fourier ptycho-tomography[20-31] for 4D imaging of the refractive index. In cFPT, a dynamic 3D specimen is illuminated from a different angle in every camera frame, so each intensity image records the specimen at its own time point. Unlike in cine CT and cine MRI, our intensity measurement is nonlinear with respect to the refractive index, and the motion of a living specimen is not periodic. In our implementation, we represent the evolving volume as dynamic Gaussian primitives, which are localized 3D elements[32] that move and deform over time. Many primitives persist through the whole sequence, so they carry the intrinsic temporal correlation of the specimen. Because the primitives are far fewer than the voxels they represent, the unknowns drop from hundreds of billions of voxel values to millions of primitive parameters, and an underdetermined problem becomes a well-constrained one. The reconstruction fits all frames jointly to recover the primitives and how they change over time. The overlap of the primitives also restores the low-spatial-frequency refractive index that voxel grids often lose. To relate the volume to the 2D intensity measurements, we develop an exact-phase scattering model where each slice imparts its exact phase delay at every angle, instead of the layered Born[33] or layered Rytov[34] approximation. cFPT requires only an LED array added to an existing microscope, with no sample labelling, no laser and no other modification. We apply cFPT to specimens that range from single bacteria and yeast cells to embryos and whole swimming organisms, with dynamics from locomotion, deformation and cell division to osmotic response and bacteriophage infection. In each case, the unit of time is no longer the volumetric scan but the camera frame.

# Results

## Principle of cine Fourier ptycho-tomography

Figure 1a shows the cFPT setup. A programmable LED array is placed beneath the specimen of a conventional microscope, and a camera records one intensity image for each LED. This configuration was first introduced for tomographic reconstruction[35] and later combined with Fourier ptychography[36] to recover the 3D refractive index from intensity measurements[20]. In static Fourier ptycho-tomography, the LEDs are scanned while the specimen is assumed to hold still, and the whole image stack is assigned to a single volume. In cFPT, the LEDs are stepped in synchrony with the camera, and every image is treated as a measurement of the specimen at its own time point. In our implementations, we used 72 LEDs with illumination numerical apertures (NA) between 0.4 and 0.7, stepped at 20 frames per second for fast dynamics (Methods).

The specimen is represented by a population of dynamic 3D primitives[32] (Fig. 1b). Each primitive carries a centre, an anisotropic covariance defined by three scales and a rotation, and a complex weight whose real and imaginary parts give the refractive-index contrast and the absorption. The centre and the shape vary with time while the weight stays constant, so that every primitive has its own motion trajectory. Evaluating the primitives at one time point and summing their footprints on a grid gives the complex refractive-index volume at that instant. We use Gaussian primitives in this work. Primitives with other kernels give an equivalent recovery (Extended Data Fig. 1).

In the reconstruction process, all frames are fitted jointly. For each time point, we render the primitives into a volume, generate the estimated intensity image for the corresponding LED, and compare it with the measurement. The mismatch is back-propagated to update the primitives and their motion. A full volume is then available at the time of every camera frame (Fig. 1c).

## Exact-phase scattering model and uniform phase transfer

The image-formation model must remain accurate for thick specimens with multiple scattering. Multi-slice models divide the specimen into thin slices and propagate the field from one slice to the next[37]. The layered Born model adds the first-order scattered field of each slice. It was introduced in seismic imaging[33] and is known in optics as the multi-layer Born model[26, 38]. Similarly, the layered Rytov model places the same first-order term in an exponent for each slice[29, 34]. In both, the phase delay of a slice is the first-order value, which is accurate only for a weak slice and a wave travelling along the optical axis. Our exact-phase model uses the exact value instead. This is the delay that a plane wave acquires in crossing a uniform layer, and it depends on both the refractive index and the propagation angle. A separable expansion applies this delay to all directions. We use the Born form of this model (exact-phase Born). A Rytov form (exact-phase Rytov) can be implemented in the same way (Methods and Supplementary Note 1).

Figure 1d compares the three models with the analytical Mie solution for a sphere of radius 5 μm and refractive-index contrast 0.10, illuminated at an NA of 0.75. The exact-phase model agrees well with the Mie solution. Over the whole image of the sphere, its root-mean-square intensity error (RMSE) is 3.0% of the incident intensity, compared with 8.3% for the layered Rytov and 30.3% for the layered Born (Supplementary Note 1 and Supplementary Fig. S1).

The primitive representation also provides uniform phase transfer. Intensity measurements encode low-spatial-frequency phase only weakly[39, 40], and a voxel grid leaves these components free to drift. In Fig. 1e, microspheres recovered by a conventional voxel-based reconstruction have an interior that sags towards the background, whereas the overlapping primitives of cFPT return a uniform refractive index across each sphere. This property does not depend on the Gaussian shape of the primitives. A Beta kernel[41], a Kaiser-Bessel kernel[42, 43] or a Student-t kernel[44] gives the same flat profile, and only the voxel grid loses the low-spatial-frequency components (Extended Data Fig. 1 and Supplementary Note 2).

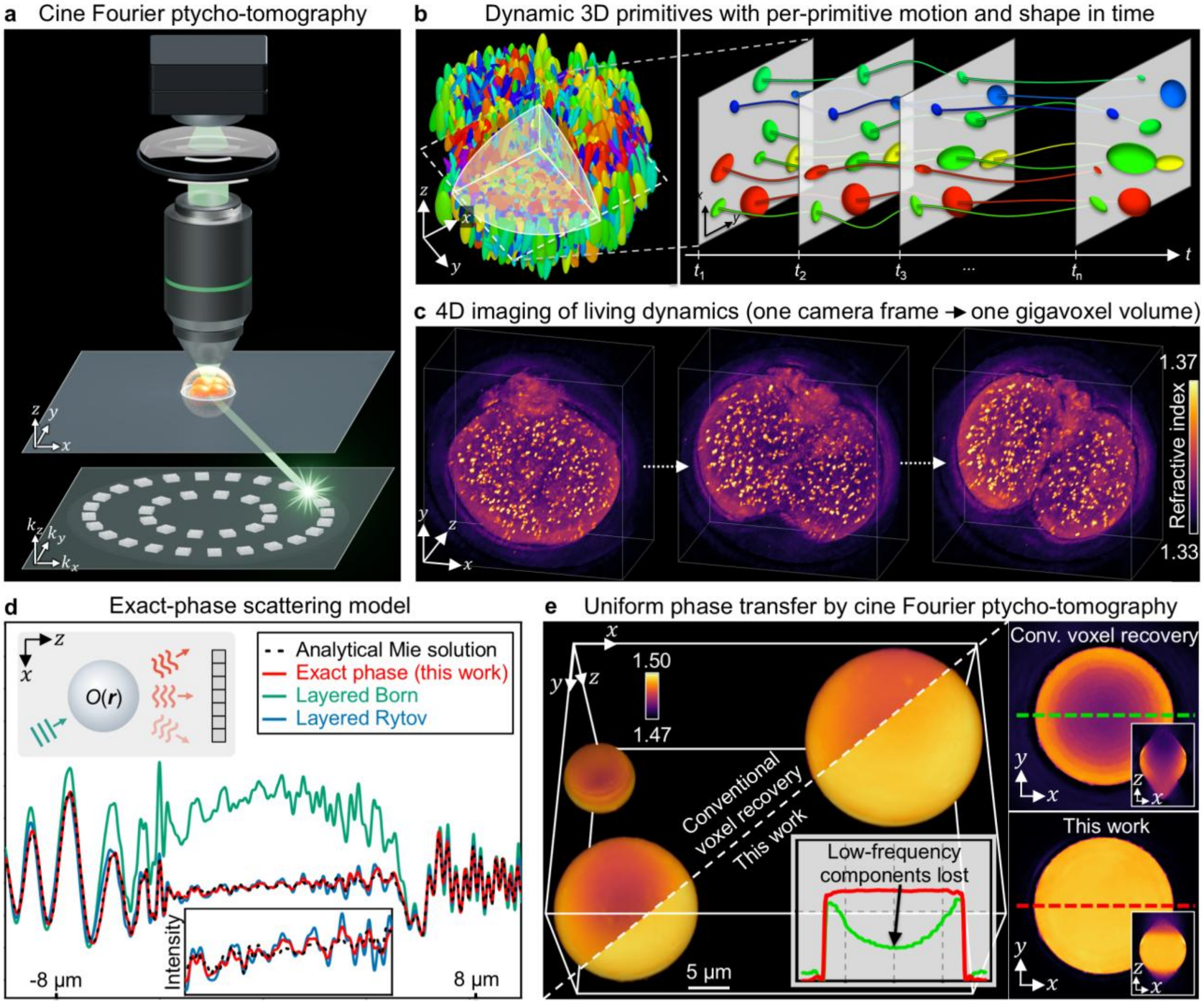

**Fig. 1 | Principle of cine Fourier ptycho-tomography.** **a,** Experimental setup where a programmable LED array changes the illumination angle with every camera frame, so that each intensity image records the specimen at its own time point. **b,** The evolving volume is modelled as dynamic 3D Gaussian primitives whose positions and shapes vary over time; evaluating the primitives at the time of any camera frame ($t_1$ to $t_n$) yields a full gigavoxel volume. **c,** Refractive-index volumes of a dynamic 3D sample. **d,** Exact-phase scattering model. Intensity profile across the image of a sphere illuminated at an NA of 0.75 (schematic, top left), calculated with the analytical Mie solution (black dashed line), the exact-phase model (red), the layered Born model (green) and the layered Rytov model (blue). **e,** Experimental demonstration of uniform phase transfer. Voxel-based recovery loses the low-spatial-frequency components whereas cFPT recovers a uniform refractive index of the microsphere.

## 4D imaging of moving organisms at 21 gigavoxels per second

We first validate cFPT in simulations (Supplementary Note 3 and Supplementary Video S1) and on microspheres moved by a translation stage (Extended Data Fig. 2). In the simulations, cFPT recovers the structure and the motion of a phantom that translates, rotates or deforms. In the experiment, the refractive-index profile of a translated microsphere coincides with its profile at the initial position. In Fig. 2 and Supplementary Video S2, we demonstrate cFPT’s capability using a freely moving nematode. The nematode scatters strongly and bends and deforms continuously, so that no two frames record the same object. Each of the 720 volumes, recorded in 36 seconds, spans about $284 \times 198 \times 28\ \mu m^3$ and contains 1.05 gigavoxels (Fig. 2a). At 20 volumes per second, this amounts to 21 gigavoxels per second, an imaging throughput that is difficult to reach when every volume requires a scan.

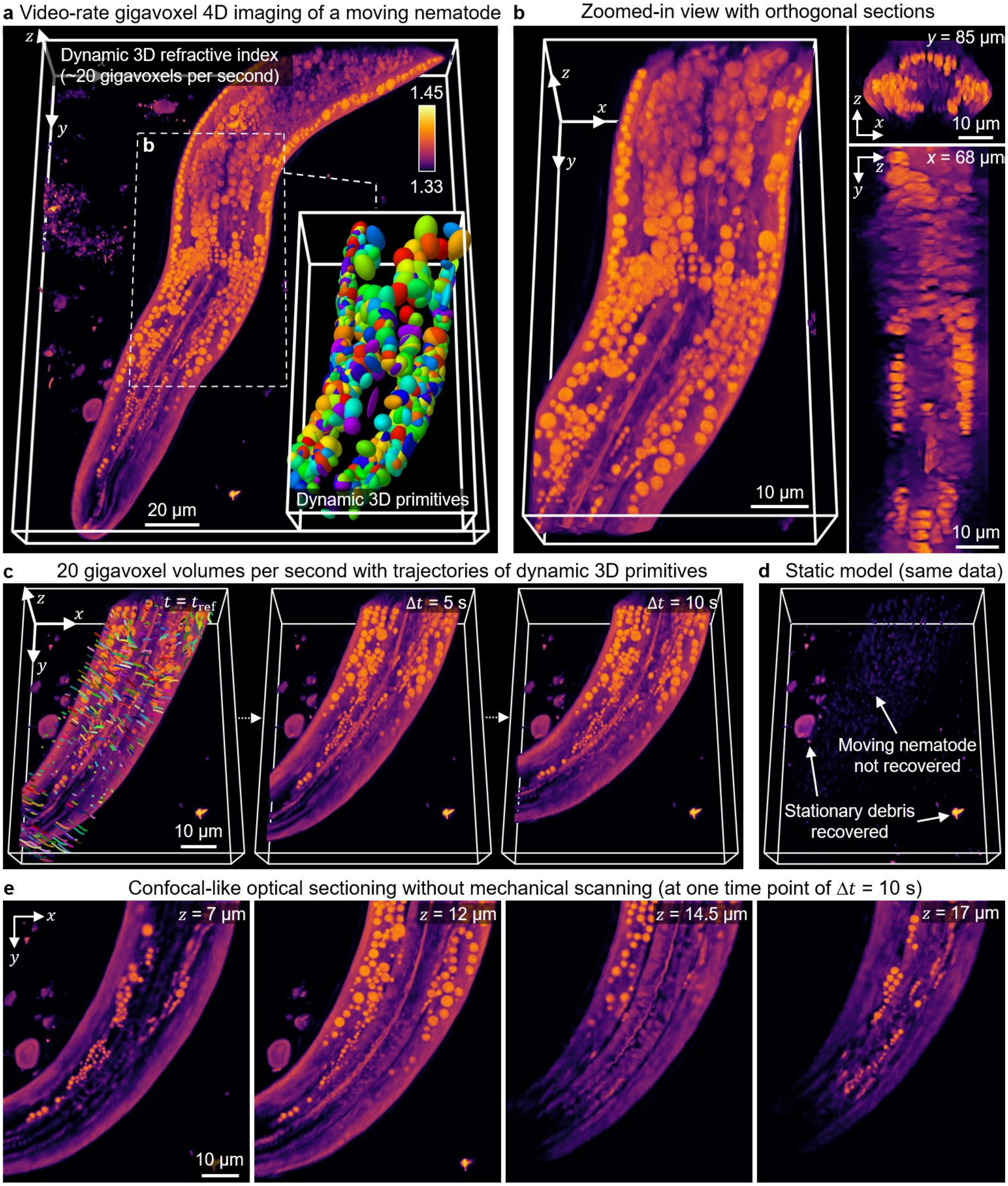

**Fig. 2 | 4D gigavoxel imaging of a freely moving nematode in water.** **a,** 3D refractive-index rendering of the moving nematode at one time point. Inset, dynamic 3D primitives of the boxed region. **b,** Magnified view of **a** (left) and orthogonal sections (right). **c,** Time-lapse volumes at $t_{ref}$, $t_{ref}$+5 s, and $t_{ref}$+10 s. The coloured curves in the first volume trace the motion trajectories of the dynamic primitives. **d,** Reconstruction with a static model. The stationary debris is recovered, but the moving nematode is not. **e,** Recovered sections at different depths, obtained without axial scanning. Also refer to Supplementary Video S2.

The dynamic primitives are also a compressed form of the 4D volume. The 2.5 million primitives and their motion describe the whole nematode sequence in little more than 100 MB. Stored on a voxel grid, the 720 volumes would occupy 3.0 TB, more than 26,000 times as much (Methods). The 4D volume is therefore never stored. Each gigavoxel volume is rendered from the primitives when it is needed, in ~0.6 s. In Fig. 2b, the recovered orthogonal sections resolve the anatomy of the nematode, where refractile granules line the body on both sides of the central lumen and are separated axially as well as laterally. Optical sections at successive depths resolve the grinder within the terminal bulb, the isthmus, the pharyngeal lumen, the intestine and the body wall (Extended Data Fig. 3). The trajectories of individual primitives follow the body as it bends and advances, and single granules can be tracked from one time point to the next (Fig. 2c). When the same images are fitted with a static model, the stationary debris is recovered but the nematode itself is lost (Fig. 2d and Extended Data Fig. 4). Unlike in confocal and light-sheet microscopy, optical sections can be computationally rendered at any depth without mechanical scanning (Fig. 2e).

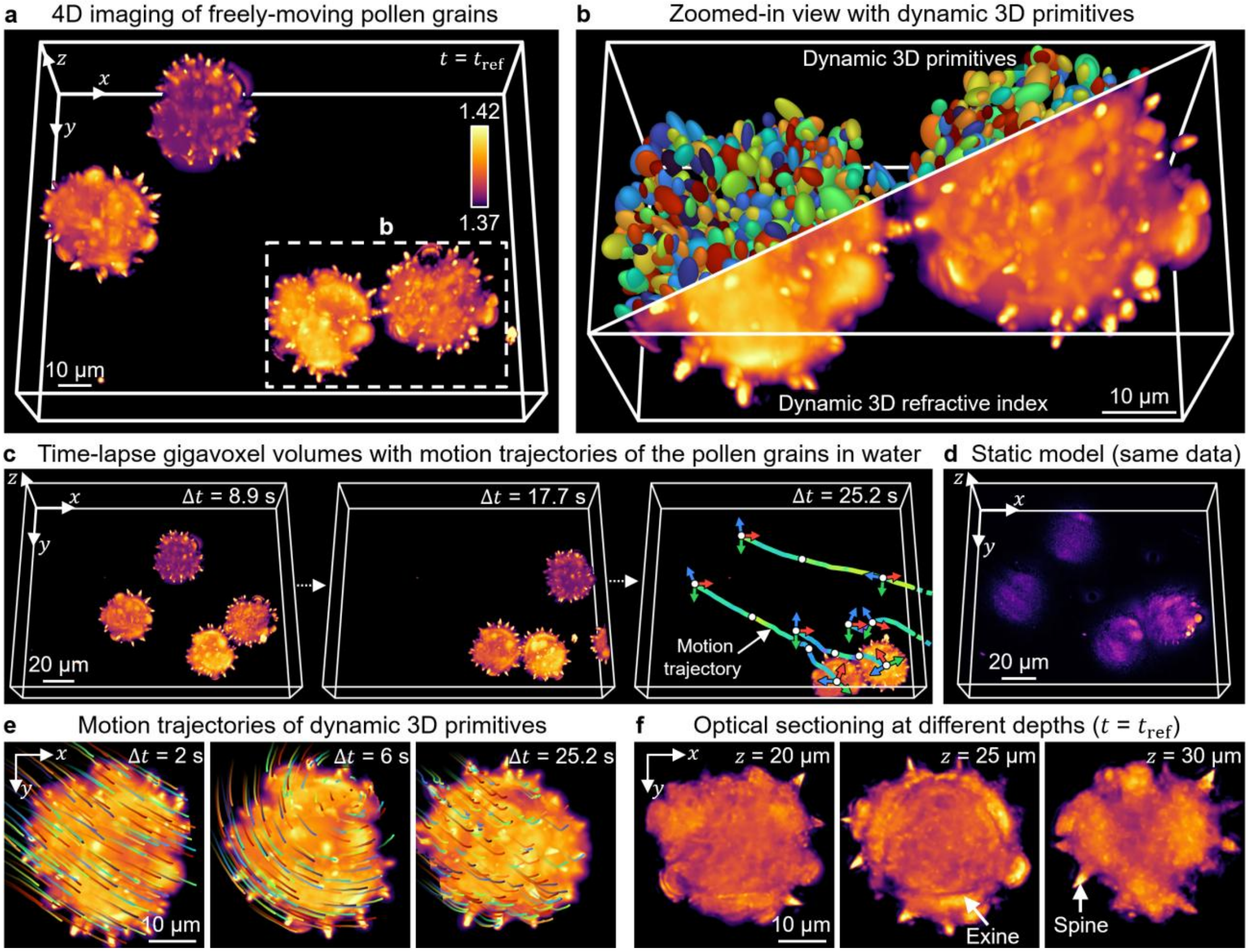

**Fig. 3 | 4D imaging and motion tracking of moving pollen grains. a,** 3D refractive-index rendering of 4 pollen grains at the reference time. **b,** Magnified view of the region in **a**, showing both the dynamic 3D primitives (upper left) and the rendered refractive index (lower right). **c,** Recovered volumes at 3 time points. In the last volume, the 4 trajectories of the grains are shown with arrows indicating the orientation of each grain. **d,** Reconstruction of the same data with a static model, in which the grains are corrupted. **e,** Motion trajectories of the dynamic primitives at $\Delta t = 2$, 6 and 25.2 s, overlaid on the recovered volume. **f,** Recovered lateral sections at different depths, resolving the exine and the spines. Also refer to Supplementary Video S3.

In Fig. 3 and Supplementary Video S3, we imaged pollen grains as they translated and rotated in water. The recovered volumes resolve the exine and the individual spines of each chrysanthemum grain. Because every primitive carries its own trajectory, the reconstruction returns the motion of the specimen directly. The trajectories of the primitives of one grain describe both its translation and its rotation (Fig. 3c,e). A static model fitted to the same images returns only a corrupted reconstruction (Fig. 3d and Extended Data Fig. 5). Figure 3f shows the different depth sections at one time point. In Extended Data Fig. 6 and Supplementary Video S4, we also recover the organelles of a swimming *Paramecium*. In Extended Data Fig. 7, we show that the joint fit handles specimens beyond the field of view of the detector. The primitives continue to represent the pollen grains and a *Paramecium* after they have left the field of view, and they represent the part of a nematode that has not yet entered it. A part of the specimen outside the field of view is not measured at that time point. It is extrapolated from the recovered primitives.

## 4D label-free imaging of embryo development

In Fig. 4, we imaged the first cleavage of a mouse embryo using cFPT. The zygote (one-cell embryo) is about 100 µm across, and orthogonal sections resolve the zona pellucida, the two pronuclei and their nucleoli (Fig. 4a,b). The time-lapse volumes follow the first mitotic division from spindle assembly through spindle elongation and cleavage furrow ingression to the formation of two daughter blastomeres, each with a nucleus and nucleoli (Fig. 4c,d). The same population of primitives represents all time points, and their positions and shapes follow the redistribution of the cell contents.

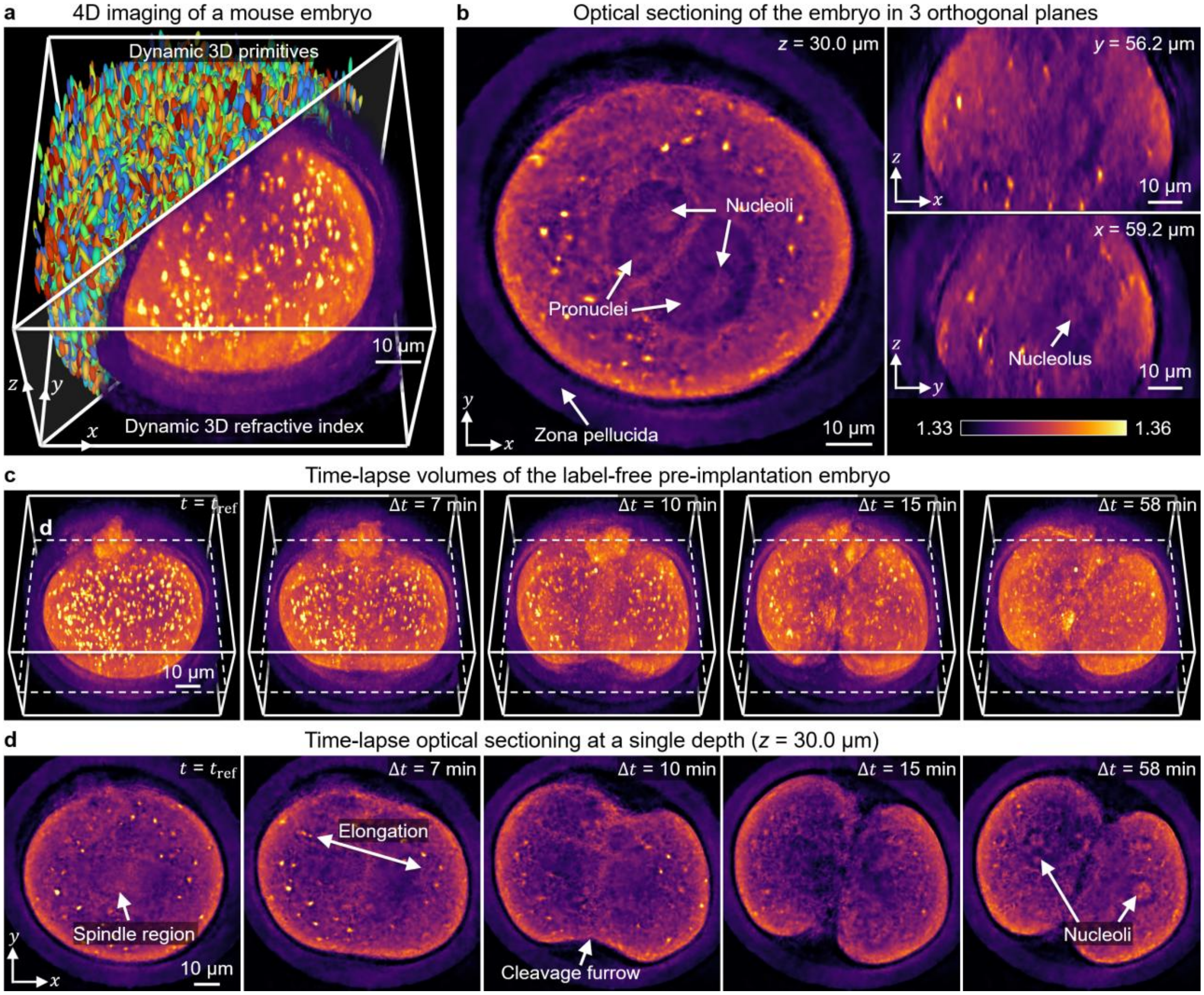

**Fig. 4 | 4D label-free imaging of early pre-implantation embryo development.** **a,** 3D rendering of the embryo, with both the dynamic 3D primitives (upper left) and the refractive index (lower right). **b,** Rendered orthogonal sections, resolving the zona pellucida, the pronuclei and the nucleoli. **c,** Time-lapse volumes, with the dashed frame marking the section shown in **d**. **d,** Lateral sections at $z$ = 30.0 µm, showing the spindle elongation, the cleavage furrow and the nucleoli of the daughter cells.

## 4D imaging of microbial dynamics from single cells to biofilms

In Fig. 5 and Extended Data Fig. 8, we followed the oleaginous yeast *Yarrowia lipolytica* as it consumed its stored lipid biomass and grew into a 3D colony. During the growth process, cells in a single layer proliferate into a dense pack several layers thick, while their large lipid droplets shrink. At $t$ = 10 h, optical sections resolve the individual cells throughout the colony, with lipid droplets as bright spots of refractive index around 1.46 and vacuoles as regions of low index (Fig. 5a,c). The refractive index of a cell can also change while its position and shape stay nearly the same. The primitives within the cell represent such a change by contracting, expanding or moving apart. At $t = 58$ h, we exposed the colony to a sorbitol shock, which draws water out of the cells and raises their refractive index (Fig. 5b,d). In the 3 marked cells of Fig. 5b, the index rose from between 1.36 and 1.40 to about 1.44 within roughly 15 s.

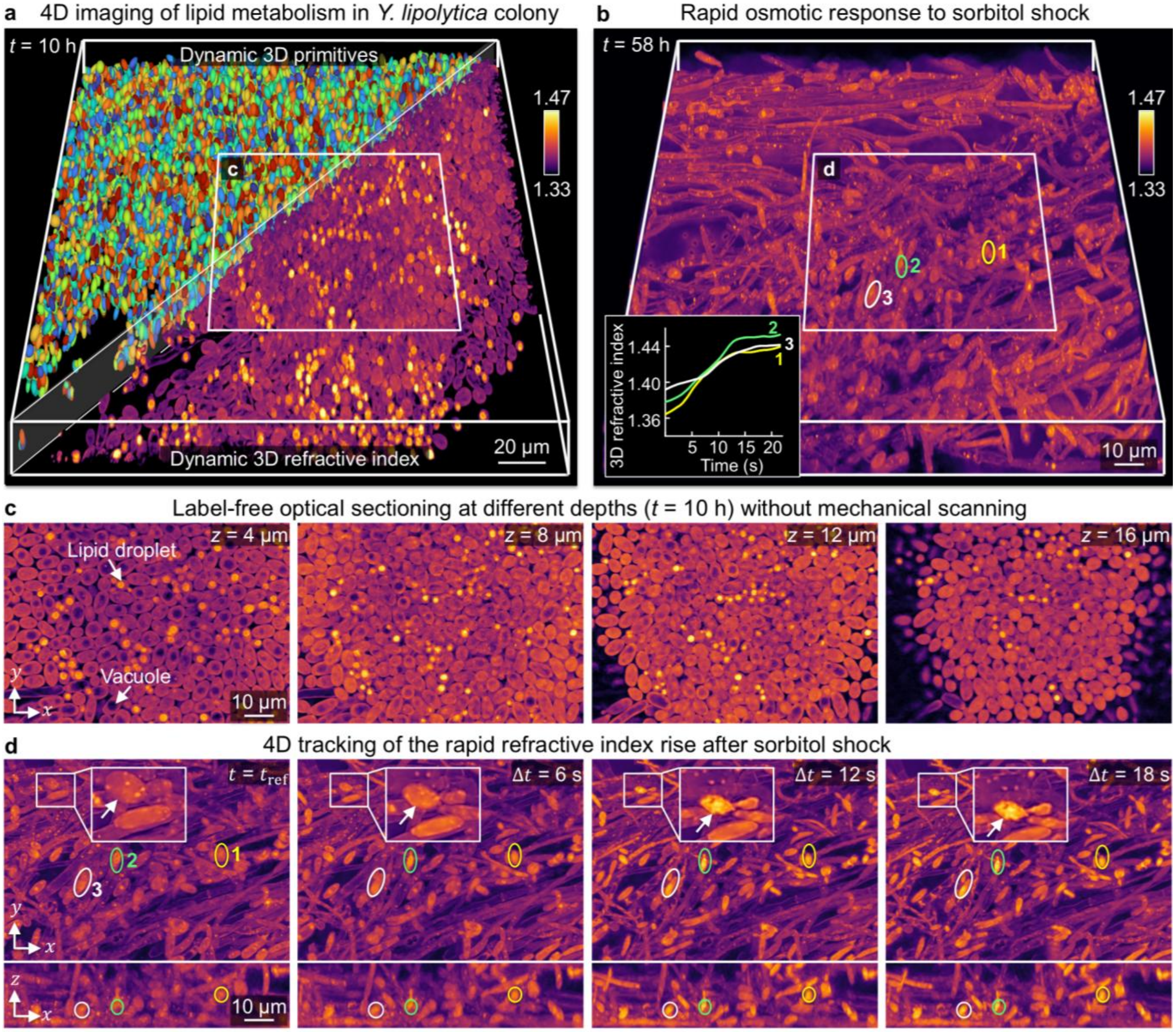

**Fig. 5 | 4D imaging of lipid metabolism and osmotic response in *Yarrowia lipolytica*. a,** 3D rendering of a *Y. lipolytica* colony at $t = 10$ h, with both the dynamic 3D primitives (upper left) and the refractive index (lower right). **b,** The colony at $t = 58$ h, during the response to a sorbitol shock. Inset, refractive index of the three marked cells over about 20 s. **c,** Lateral sections of the boxed region in **a** at depths $z = 4$, 8, 12 and 16 μm, resolving lipid droplets and vacuoles (arrows). **d,** Lateral (top) and axial (bottom) sections of the boxed region in **b**, tracking the rapid rise in refractive index after the shock.

In Fig. 6 and Supplementary Video S5, we also followed the infection of *Escherichia coli* by bacteriophage T4. The field of view contains thousands of bacteria, each about 1 μm wide, which lyse one after another until the population thins (Fig. 6a and Extended Data Fig. 9). In the cell shown in Fig. 6b, the refractive index rises from about 1.35 to 1.38 over about 50 min, which we attribute to the accumulation of progeny virions, and the rod-shaped cell rounds up. The cell reaches its highest index at 68 min 55 s and has burst 1 s later. Such events last a few seconds and occur at unpredictable times and places, so capturing them requires an uninterrupted sequence with a volume at every frame. A static model still recovers the stationary cells sharply, but a cell that lyses appears only as a faint average of its states before and after the event. With dynamic primitives, each of three cells is seen intact, lysing and lysed in successive volumes (Extended Data Fig. 10).

Finally, cFPT resolves densely packed, multilayered bacterial biofilms. Biofilms are commonly imaged by confocal fluorescence microscopy, which requires labelling and can cause phototoxicity during long observations[45]. cFPT images them without labels. In a dome-shaped *Klebsiella* colony, the 3D rendering and an axial section show the biofilm over its full thickness (Fig. 6c), and lateral sections at depths between 2.55 and 8.85 μm resolve the individual bacteria (Fig. 6d).

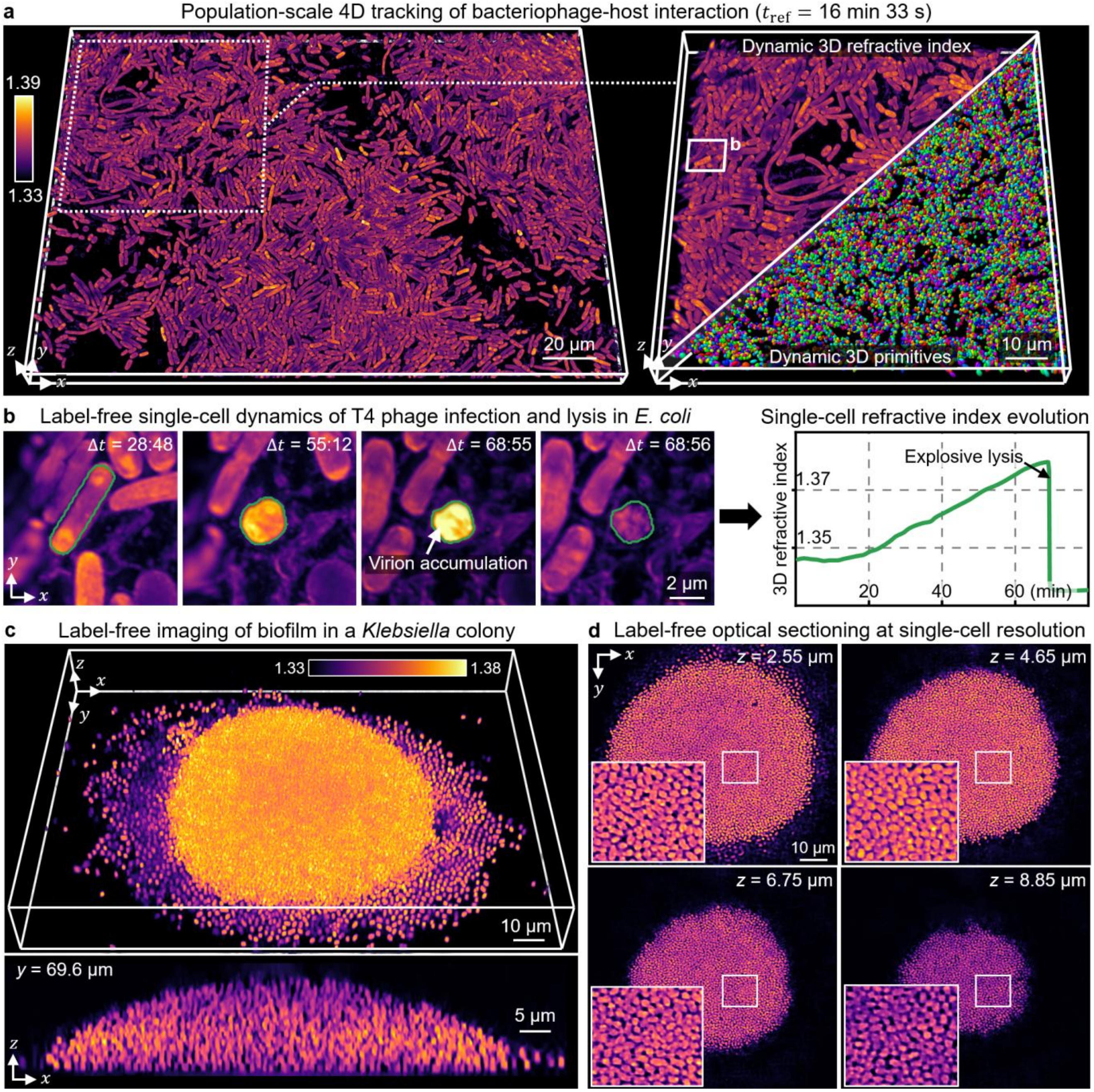

**Fig. 6 | Label-free 4D imaging of bacteriophage infection and of a *Klebsiella* biofilm.** **a,** 3D refractive-index rendering of *Escherichia coli* infected by bacteriophage T4 at the reference time point (left) and magnified view of the dotted region (right), with both refractive index (upper left) and dynamic 3D primitives (lower right). The white box marks the region shown in **b**. **b,** Time-lapse sections of a single cell at different time points and refractive index of the outlined cell as a function of time (right). The outline marks the tracked cell and the arrow the accumulation of virions before lysis. The index rises as virions accumulate and drops abruptly on lysis. **c,** 3D refractive-index rendering of a *Klebsiella* colony (top) and its x-z section (bottom). **d,** Lateral sections of the colony at different depths. For phage-host infection, also refer to Supplementary Video S5.

# Discussion

We have introduced cFPT, which treats 4D refractive-index imaging as the recovery of dynamic 3D primitives. Every camera frame is a measurement of the specimen at its own time point, and one population of primitives is fitted to all frames. In our demonstration, these primitives compress the 4D volume by more than 26,000 times, so the reconstruction solves for millions of primitive parameters instead of hundreds of billions of voxel values. This reduction of unknowns turns an underdetermined problem into a well-constrained one. The overlap of the primitives further restores the low-spatial-frequency refractive index that voxel grids often lose. Each primitive also carries its own trajectory, so the motion of the specimen can be read directly from the reconstruction (Figs. 2 and 3), and primitives can be selected, counted and tracked without a separate analysis of the rendered volumes. The exact-phase scattering model keeps the forward calculation accurate for thick specimens at high illumination angles. Earlier time-correlated implementations are confined to thin, adherent cells whose structures stay nearly in place[10, 23, 27], whereas cFPT recovers gigavoxel volumes of moving specimens at every camera frame.

cFPT has several limitations. First, it relies on temporal correlation. Two successive frames differ in illumination angle as well as in time, and the two effects can be separated only if the specimen varies smoothly. A structure that changes completely from one frame to the next is not constrained by the neighbouring frames. In simulations, the recovery degrades as the displacement or the rotation of the object between consecutive frames increases (Supplementary Note 3 and Supplementary Video S1). Second, the exact-phase model describes forward scattering and does not account for reflections or strongly back-scattering specimens. Third, the scattering model is scalar and does not describe birefringent structures. A tensorial model with polarization-resolved measurements[28, 31, 46, 47] could map the 4D optical anisotropy of moving specimens. Fourth, cFPT currently maps only the refractive index and has no molecular specificity. Deep-ultraviolet LEDs could add label-free molecular contrast[48].

cFPT can be extended in several ways. A Gaussian primitive has a closed-form diffraction pattern under single scattering, as a sphere has in Mie theory[49]. The image could therefore be computed directly from the primitives. The explicit primitives could also serve as the input for tracking, segmentation and lineage analysis. cFPT could also be implemented in a flow-cytometry format for cell screening[8, 50]. The same strategy could be carried to extreme ultraviolet, X-ray and electron ptychography[51] for imaging sample dynamics. It could also be applied to confocal and light-sheet microscopy, where every point or plane of a volume is recorded at a different time.

In summary, cFPT recovers a gigavoxel refractive-index volume at every camera frame and is simple to adopt. A $20 LED array can convert most existing microscopes into a high-throughput cFPT platform, and the acquisition needs no labelling, no laser and no major hardware modification. We expect cFPT to be useful for studies of in vitro fertilization, embryo development, host-pathogen interactions, biofilm formation and the behaviour of living organisms, in which the specimen cannot be held still during a volumetric scan.

# Methods

**cFPT setup and data acquisition.** Unless stated otherwise, experiments were performed on a regular upright microscope comprising a 60×, 1.4-NA objective and a programmable RGB LED array placed 21 mm beneath the specimen. Red illumination (630 nm) was used throughout, except for the phage-host infection, which was imaged with blue LEDs (475 nm). Two rings of LEDs were used, an inner ring of 24 and an outer ring of 48, giving 72 LEDs with illumination NAs between 0.4 and 0.7. Images were recorded with a monochrome camera (Sony IMX492) at 2 × 2 binning (4,144 × 2,824 binned pixels of 4.63 µm). The LEDs were lit one per camera frame at up to 20 frames per second. The mouse embryo of Fig. 4 was imaged on a second setup with a 20×, 0.75-NA objective and an outer ring of 48 LEDs at an illumination NA of ~0.7.

**4D object representation via dynamic 3D primitives.** The complex refractive-index contrast of the specimen at position $\mathbf{r} = (x, y, z)$ and time $t$, $\Delta n(\mathbf{r}, t) = n(\mathbf{r}, t) - n_m$, where $n_m$ is the refractive index of the medium, is represented by $N$ anisotropic 3D Gaussian primitives,

$$\Delta n(\mathbf{r}, t) = \sum_{j=1}^{N} w_j \exp\left[-\frac{1}{2}\left(\mathbf{r} - \boldsymbol{\mu}_j(t)\right)^T \boldsymbol{\Sigma}_j^{-1}(t)\left(\mathbf{r} - \boldsymbol{\mu}_j(t)\right)\right] \tag{1}$$

Here $\boldsymbol{\mu}_j$ is the centre of primitive $j$, $\boldsymbol{\Sigma}_j = \mathbf{R}_j \mathbf{S}_j \mathbf{S}_j^T \mathbf{R}_j^T$ is its covariance, built from three scales $\mathbf{S}_j$ and a rotation $\mathbf{R}_j$, and $w_j$ is its complex weight. The real part of $w_j$ is the refractive-index contrast and the imaginary part the absorption. Each primitive has a rest state, and both its centre and its shape (the scales and the rotation) vary over time. The displacement of the centre and the change of the shape are optimized together with the primitives. The reconstruction grid is larger than the detector field of view, so primitives can represent parts of the specimen outside it (Extended Data Fig. 7). For every camera frame, the primitives are evaluated at the time stamp of the frame and rendered onto a voxel grid by a voxelizer adapted from $R^2$-Gaussian[52], which returns analytic gradients for all primitive parameters. The nematode reconstruction of Fig. 2 uses 2.5 million primitives.

**Exact-phase scattering model.** For each camera frame, the time $t$ is fixed and the scattering model computes the camera image from the rendered 3D volume, whose complex refractive index is $n = n_m + \Delta n$. For light of wavelength $\lambda$ and wavenumber $k_0 = 2\pi / \lambda$, the specimen can be described by the scattering potential $V = k_0^2(n^2 - n_m^2)$, which is a function of the position $(x, y, z)$ and is zero outside the specimen. The volume is divided along the optical axis $z$ into $N_z$ slices of thickness $\Delta z$, and the field is passed from one slice to the next[37]. We write $u_l(x, y)$ for the field that enters slice $l$, $U_l(k_x, k_y)$ for its 2D Fourier transform and $V_l(x, y)$ for the scattering potential of the slice, which is $V(x, y, z)$ at $z = z_l$. The plane wave with the lateral wavevector $(k_x, k_y)$ has the axial wavenumber $k_z = \sqrt{n_m^2 k_0^2 - k_x^2 - k_y^2}$ in the medium. If the slice were empty, this wave would be multiplied by $e^{ik_z \Delta z}$ on crossing it, which gives the propagated field $U_l^{\text{propagated}}(k_x, k_y) = e^{ik_z \Delta z}\, U_l(k_x, k_y)$. The layered Born step[33, 38] gives the field that enters the next slice as the propagated field in the empty medium plus the field that the slice scatters to first order in its potential,

$$U_{l+1}(k_x, k_y) = U_l^{\text{propagated}}(k_x, k_y) + \Delta z\, G(k_x, k_y)\, \text{FT}\{V_l(x, y)\, u_l(x, y)\} \tag{2}$$

where FT is the 2D Fourier transform and $G(k_x, k_y) = ie^{ik_z \Delta z} / (2k_z)$ is the Green function of the medium. The exact result is known for a laterally uniform slice of refractive index $n$, in which the potential is the same at every lateral position, $V_l(x, y) = V$. In this slice, the axial wavenumber becomes $\sqrt{n^2 k_0^2 - k_x^2 - k_y^2}$, and the wave is multiplied by $e^{ik_z \Delta z}\, e^{i\varphi}$ on crossing the slice, where

$$\varphi(V, k_z) = \Delta z \left( \sqrt{n^2 k_0^2 - k_x^2 - k_y^2} - k_z \right) = \Delta z \left( \sqrt{k_z^2 + V} - k_z \right) \tag{3}$$

The exact phase $\varphi$ here is the delay that the slice adds to propagation in the medium. The reported exact-phase Born step keeps the form of equation (2) and replaces the first-order scattered field by one that returns the exact phase for every direction of propagation. We define the following effective scattering potential $F$ to replace $V_l$ in equation (2):

$$F(V, k_z) = \frac{2k_z}{i\, \Delta z} \left( e^{i\varphi(V, k_z)} - 1 \right) \approx \sum_{m=1}^{M} A_m(V)\, B_m(k_z) \tag{4}$$

In the specimen, $F$ depends on the position through $V_l(x, y)$ and on the direction through $k_z$, so it cannot be applied as a single multiplication in real space or in Fourier space. The layered Born step corresponds to replacing $e^{i\varphi}$ in equation (4) by its linearized form $1 + i\varphi_{\text{linearized}}$, where $\varphi_{\text{linearized}} = V\Delta z / (2k_z)$ is $\varphi$ to first order in $V$. The factor $2k_z$ then cancels, and $F$ reduces to $V_l(x, y)$, which depends only on the position and is therefore applied as a single multiplication in real space, as in equation (2). This linearization is accurate only for a weak slice. Here, we keep the exact phase and approximate $F$ by $M$ separable terms in equation (4), where $A_m$ multiplies the field in real space and $B_m$ multiplies its spectrum. The $M$ terms are the leading terms of the singular value decomposition of $F$, computed once for the range of $V$ and $k_z$ of the experiment. The exact-phase Born step can be written from these terms:

$$U_{l+1}(k_x, k_y) = U_l^{\text{propagated}}(k_x, k_y) + \Delta z \sum_{m=1}^{M} B_m(k_z)\, G(k_x, k_y)\, \text{FT}\{A_m[V_l(x, y)]\, u_l(x, y)\} \tag{5}$$

We typically use $M = 2$ or 3 in our implementations and equation (5) is applied slice by slice. The field that leaves the last slice is propagated back to the focal plane and filtered by the pupil of the objective, and its squared modulus gives the predicted image. An exact-phase Rytov step can be implemented in the same way, with an effective potential of its own. The detailed derivations and the performance of both steps are given in Supplementary Note 1.

**Reconstruction.** All parameters were optimized jointly with captured intensity frames. One epoch visited every time point once in a random order. Each step rendered the volume at one time point and compared the predicted amplitude with the square root of the measured intensity. The data term was the sum of a smooth-L1 term and an L2 term on the four sub-bands of an undecimated Haar wavelet transform[53]. A 3D total-variation term was added to suppress noise while preserving sharp boundaries. The pupil function of the objective was expanded in 12 Zernike polynomials and their coefficients were recovered together with the specimen[53]. The primitives were initialized at random positions inside the field of view with small random weights, and their number was kept fixed. For specimens that have little change during the acquisition, the trajectories of the primitives are set to zero, and their shapes are kept constant, so that all frames constrain a single volume. The microsphere in Extended Data Fig. 1, the static-model reconstructions of Figs. 2d, 3d, and Extended Data Figs. 4d, 5d, 10d were reconstructed in this way.

**4D data compression and storage.** The refractive index reconstruction is stored as primitives and their motions. For Fig. 2 and Supplementary Video S2, we used 2.5 million primitives with $2.86 \times 10^7$ parameters, or 114 MB in single precision to store the 4D data. For conventional voxel reconstruction, the 720 volumes of $3,680 \times 2,560 \times 111$ voxels would occupy 3.0 TB in the same precision, about 26,000 times more.

**Comparison with voxel grids and other kernels.** For the comparison of Fig. 1e, the Gaussian primitives were replaced by a voxel grid in which the refractive index of every voxel is a free parameter, with the same images, forward model, loss and optimizer. For the comparison of Extended Data Fig. 1, the Gaussian kernel was replaced by a Beta kernel[41], a Kaiser-Bessel kernel[42, 43] or a Student-t kernel[44], or by the voxel grid, and the same images of a microsphere were reconstructed with each representation. Also refer to Supplementary Note 2.

**Pre-implantation embryo development.** Female mice (C57BL/6J or B6D2F1/J, 6 weeks old; Jackson Laboratory) were superovulated with pregnant mare’s serum gonadotrophin and human chorionic gonadotrophin (hCG). Zygotes were collected in M2 medium 22 h after hCG injection and transferred to 10 µL droplets of KSOM medium ($n \approx 1.33$) on a 35 mm glass-bottom dish. The droplets were overlaid with oil, the dish was covered with a lid, and the entire imaging setup was maintained in a humidified incubator at 37 °C and 5% $CO_2$ throughout imaging.

**Lipid metabolism and osmotic shock in oleaginous yeast.** The yeast *Yarrowia lipolytica* (strain W29) was first grown for one week on a shaker in a liquid medium with a carbon-to-nitrogen ratio of 120. The cells were then inoculated onto a pad of YPD agar on a glass slide and covered with a coverslip, leaving a gap at one edge for the later addition of solution. The coverslip and the gap were sealed with VALAP (a mixture of vaseline, lanolin and paraffin) to keep the agar from drying during imaging. For the osmotic-shock experiment, the VALAP over the gap was scraped away and 1 M sorbitol solution was added through the gap.

**Phage-host infection.** *Escherichia coli* B (ATCC 11303) was grown in LB medium. A drop of the culture was spotted onto an LB agar pad on a glass slide and incubated at 37 °C for 2 h. A drop of T4 phage lysate (Carolina Biological Supply) was then applied to the bacteria, and a coverslip was placed on top. The slide was incubated at 37 °C for a further 1 h to allow phage adsorption and infection before imaging.

**Bacterial biofilm imaging.** *Klebsiella pneumoniae* subsp. *pneumoniae* (ATCC 13883) was inoculated onto a pad of LB agar on a glass slide and incubated at 37 °C. A coverslip was then placed on top for imaging.

## Data availability

The data supporting the findings of this study are available within the paper and its Supplementary Information. The experimental datasets are available in the Zenodo repository listed in Supplementary Note 4.

## Code availability

The code implementing cFPT, including the dynamic Gaussian primitives, the Gaussian voxelizer and the exact-phase scattering model, is available in the Zenodo repository listed in Supplementary Note 4. Installation instructions and reconstruction notebooks are also provided in Supplementary Note 4.

## Acknowledgements

We thank Prof. Magdalena Zernicka-Goetz and Dr. Shihui Chen (Division of Biology and Biological Engineering, California Institute of Technology) for preparing the mouse embryos used in this study. This work was partially supported by the Department of Energy SC0025582, the National Institutes of Health R01-EB034744, and the National Science Foundation 2621762. Q.Z. acknowledges the support of the G.E. fellowship.

## Author contributions

G.Z. conceived the original concept of cine Fourier ptycho-tomography and developed the exact-phase scattering model. Q.Z., Z.H. and Z.Z. developed the reconstruction framework with the dynamic 3D primitives. Z.H., Q.Z., Z.Z., Q.M., Z.M., and R.W. built the imaging system and acquired the datasets. Z.D. and C.Y. acquired the mouse embryo dataset. N.U. and D.G. prepared the bacterial and bacteriophage specimens. M.L., C.A. and A.B. designed the lipid-metabolism experiments. Q.Z., Z.H., Z.Z. and Q.M. prepared the display items and Supplementary Videos. Q.Z., Z.H., and Z.Z. prepared the Supplementary Information. R.W., B.F., M.G.G., Q.W., D.B., and G.Z. participated in the discussion and interpretation of the results. Q.Z. and G.Z. wrote the manuscript with input from all authors.

## Ethics declarations

All procedures involving mice were approved by the Institutional Animal Care and Use Committee of the California Institute of Technology (protocol 1874) and were performed in accordance with NIH guidelines.

## Competing interests

G.Z. and C.Y. are named inventors of related patents on 2D Fourier ptychography and 3D Fourier ptycho-tomography. G.Z. declares financial interests in Instant Imaging Technology LLC and Pathware Inc., which did not support this work. The other authors declare no competing interests.

## Supplementary information

Supplementary Note 1 | Exact-phase scattering model and comparison with the layered Born and layered Rytov models.

Supplementary Note 2 | Kernels of the primitive representation: Gaussian, Beta, Kaiser-Bessel, Student-t and the conventional voxel.

Supplementary Note 3 | Numerical simulations of cFPT.

Supplementary Note 4 | Open-source code and datasets for cFPT.

Supplementary Fig. S1 | Error of the multi-slice models against the Mie solution for three index contrasts.

Supplementary Fig. S2 | Simulation of cFPT for a translating object.

Supplementary Fig. S3 | Simulation of cFPT for a rotating object.

Supplementary Fig. S4 | Simulation of cFPT for a deforming object.

Supplementary Table 1 | The 4 multi-slice models under comparison.

Supplementary Table 2 | Intensity error of the multi-slice models against the Mie solution.

Supplementary Table 3 | Representations compared in Extended Data Fig. 1.

Supplementary Video S1 | Simulations of cFPT for translating, rotating and deforming objects.

Supplementary Video S2 | Video-rate 4D imaging at 21 gigavoxels per second.

Supplementary Video S3 | Video-rate 4D imaging and motion tracking of pollen grains.

Supplementary Video S4 | Video-rate 4D imaging of a swimming *Paramecium*.

Supplementary Video S5 | Video-rate 4D imaging of bacteriophage T4 infection and lysis of *Escherichia coli*.

# Extended Data

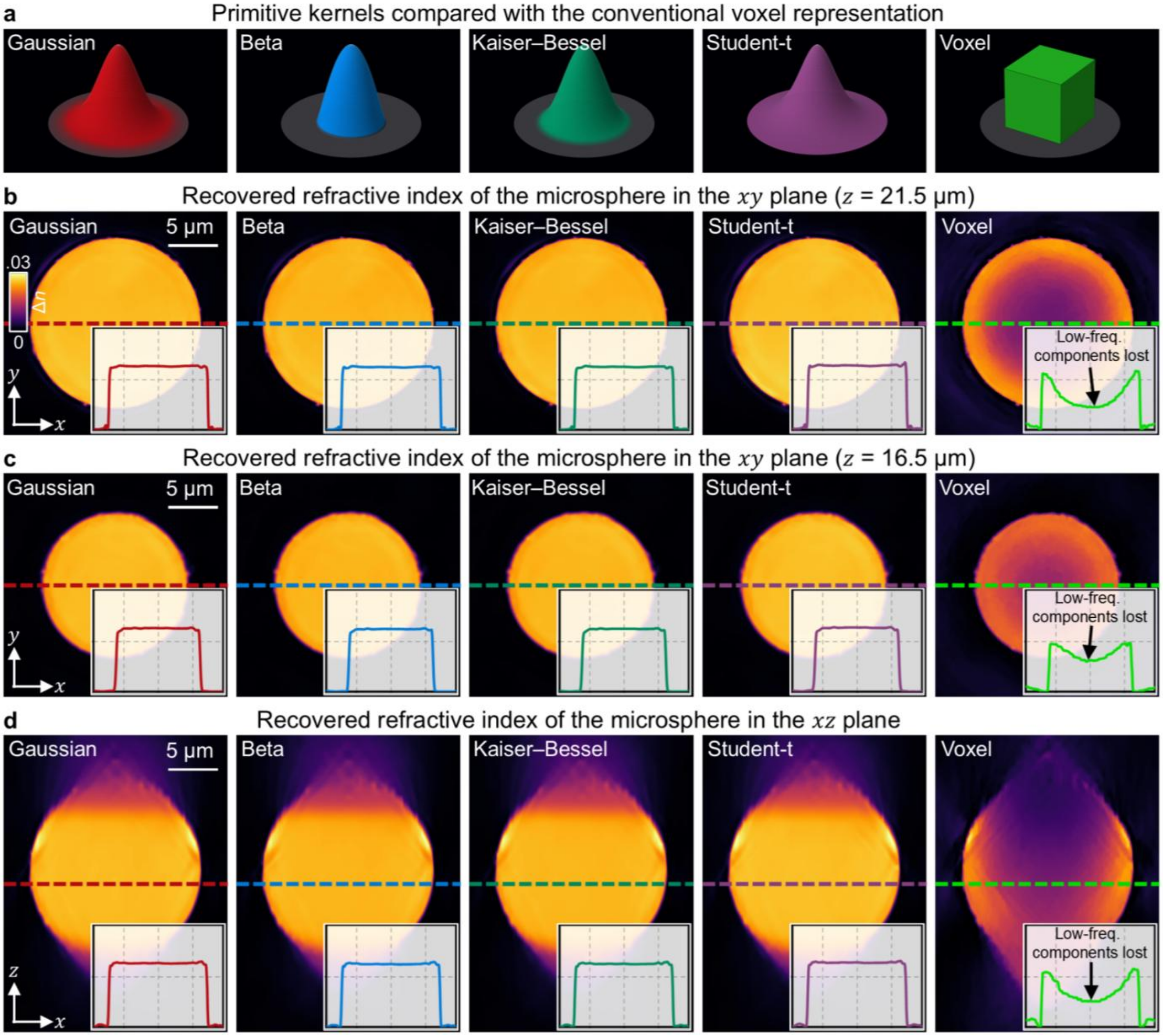

**Extended Data Fig. 1 | Uniform phase transfer with different primitive kernels and conventional voxel. a,** Shapes of the Gaussian, Beta, Kaiser-Bessel and Student-t kernels and of a conventional voxel. **b,c,** Lateral (x-y) sections of a microsphere recovered with each representation at depths $z$ = 21.5 µm (**b**) and 16.5 µm (**c**). **d,** Axial (x-z) sections of the same microsphere. Insets, profiles of the refractive-index contrast along the dashed lines. The four kernels recover a uniform refractive index across the sphere, whereas the voxel grid loses the low-spatial-frequency components.

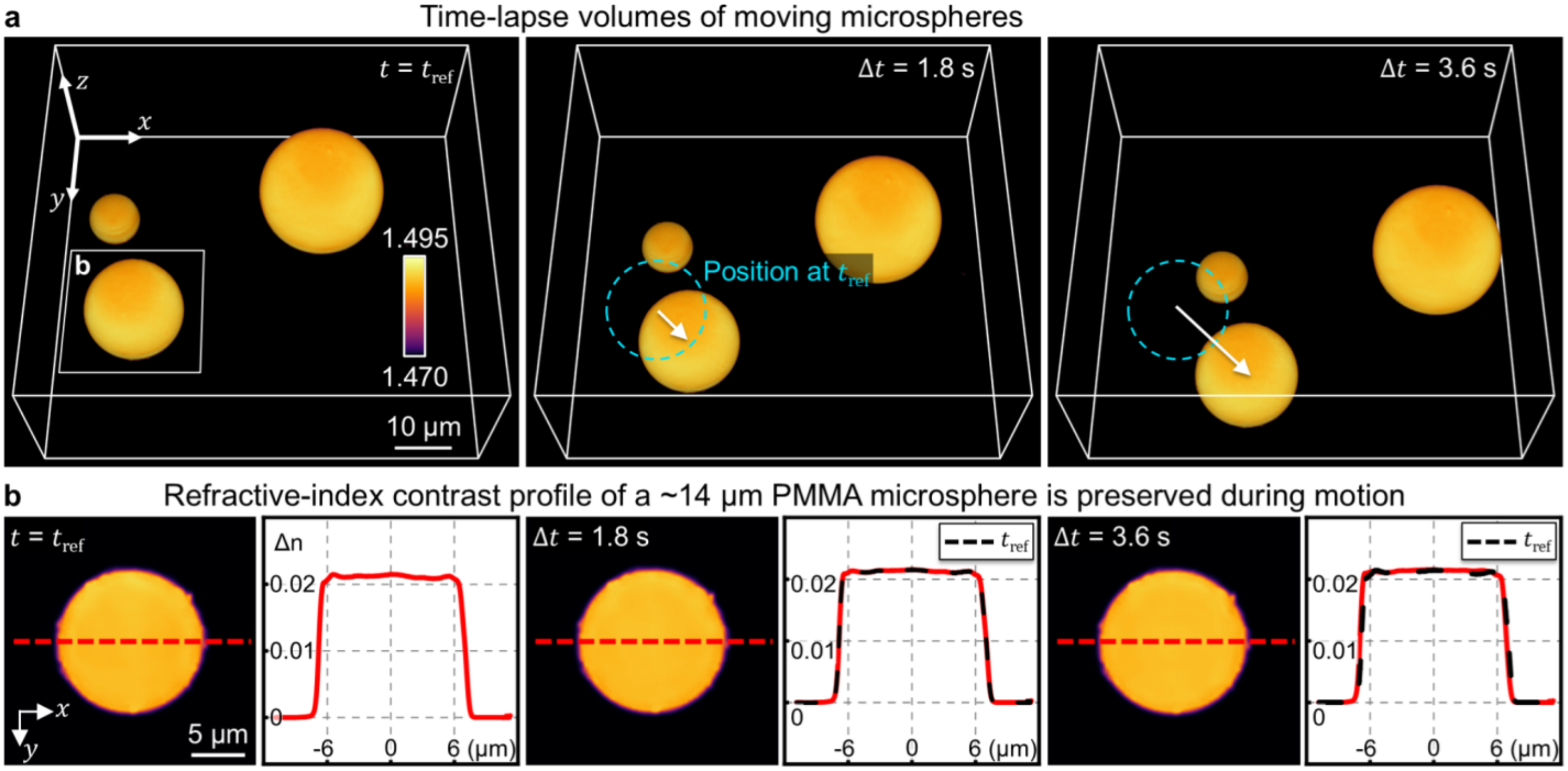

**Extended Data Fig. 2 | Refractive-index recovery of moving microspheres. a,** Time-lapse volumes of microspheres at the reference time $t_{ref}$ and at $\Delta t = 1.8$ and 3.6 s. The dashed circle marks the position of the boxed microsphere at $t_{ref}$ and the arrow its displacement. **b,** Lateral sections of the boxed poly(methyl methacrylate) microsphere (~14 µm in diameter) at the three time points and profiles of the refractive-index contrast $\Delta n$ along the red dashed lines. The profile at $t_{ref}$ (black dashed line) is overlaid on the later profiles (red), showing that the profile is preserved during motion.

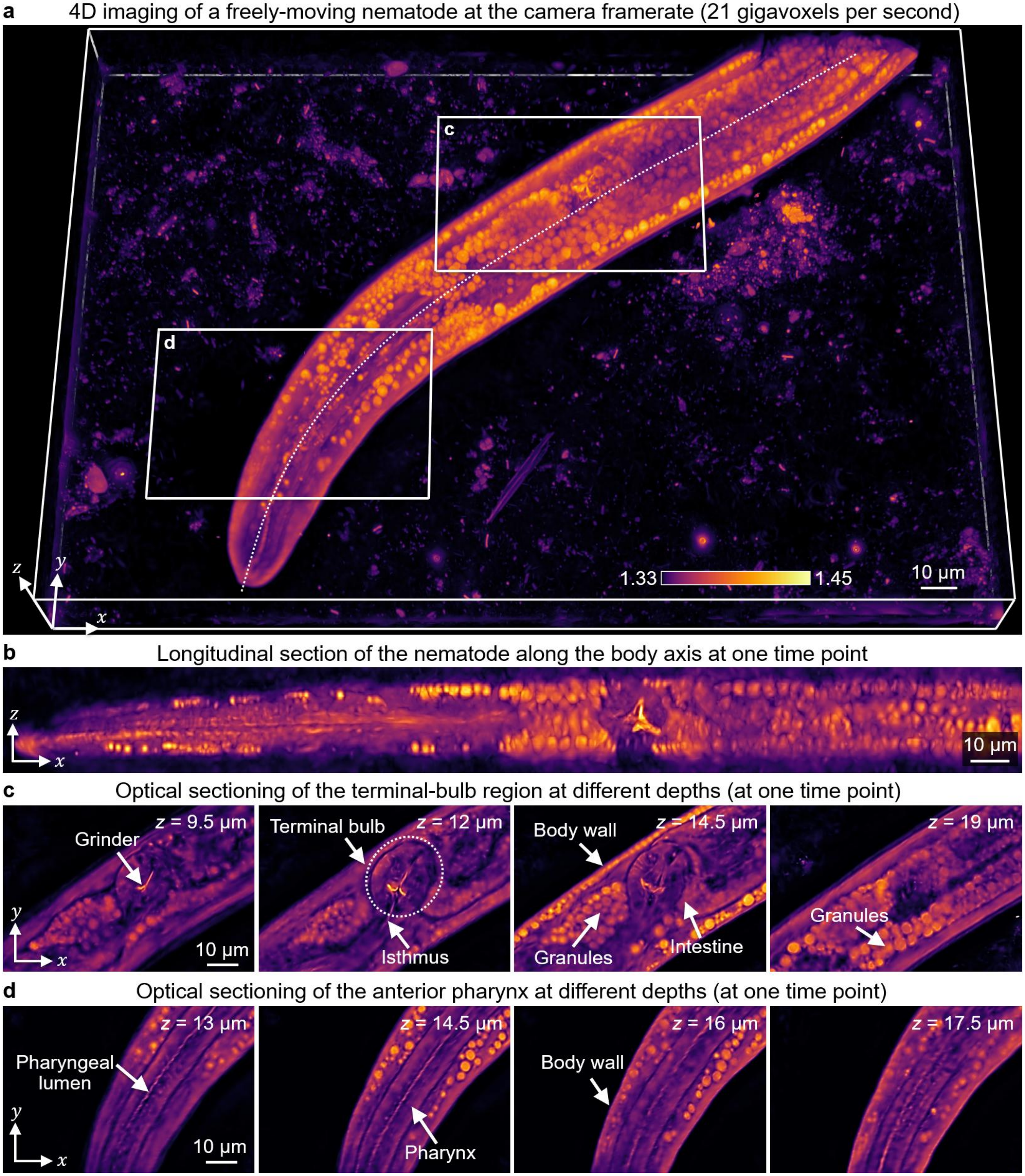

**Extended Data Fig. 3 | 4D gigavoxel volumetric imaging of a moving nematode.** **a,** 3D refractive-index rendering of the nematode at one time point. The dotted curve marks the body axis and the boxes the regions shown in **c** and **d**. **b,** Longitudinal section along the body axis. **c,** Lateral sections of the terminal-bulb region at depths $z$ = 9.5, 12, 14.5 and 19 µm, resolving the grinder, the terminal bulb, the isthmus, the intestine, the body wall and granules. **d,** Lateral sections of the anterior pharynx at $z$ = 13, 14.5, 16 and 17.5 µm, showing the pharyngeal lumen and the body wall. Also refer to Supplementary Video S2.

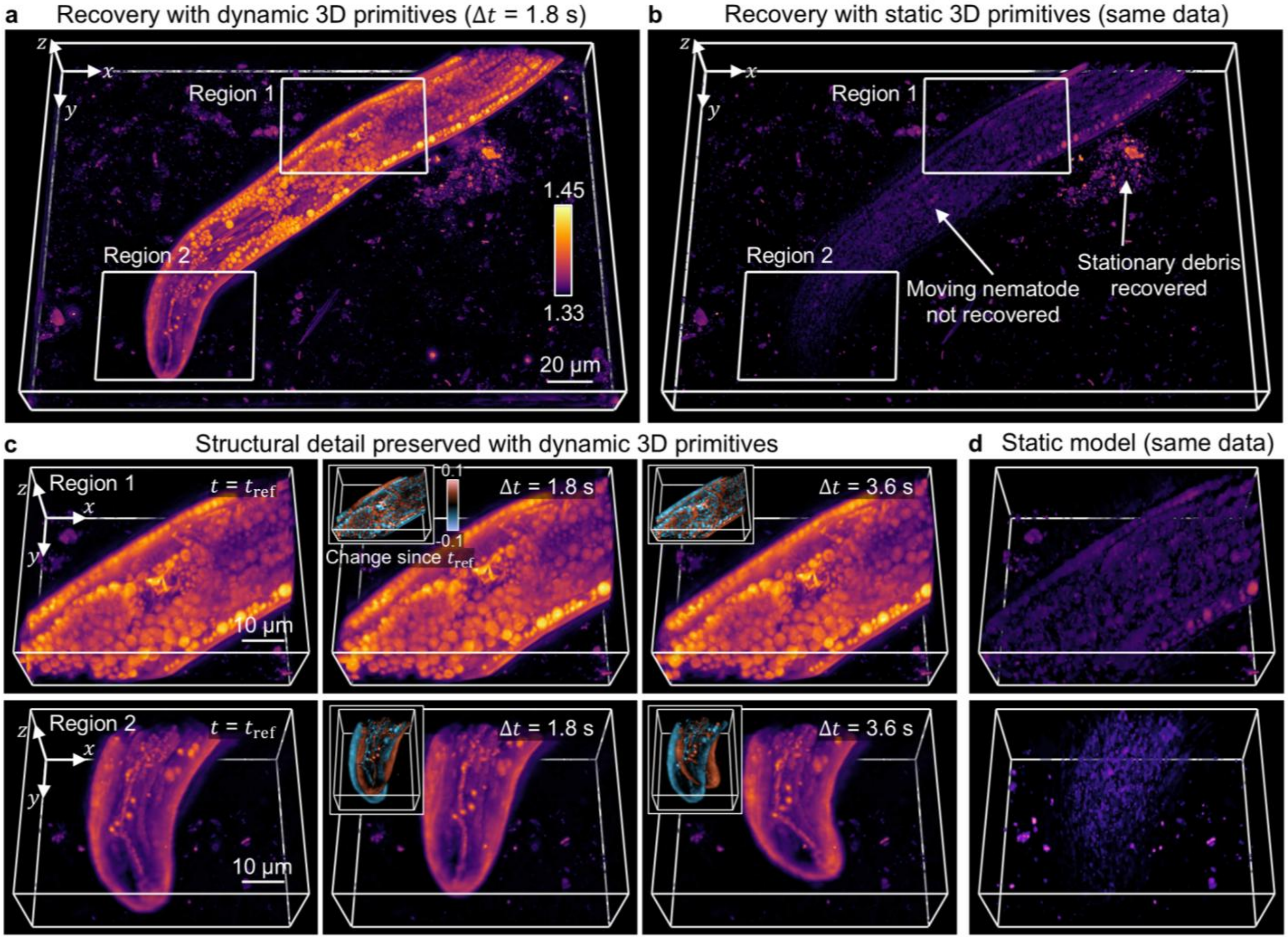

**Extended Data Fig. 4 | Dynamic primitives are required to recover a moving nematode.** **a,** Refractive index recovered with dynamic 3D primitives, shown at $\Delta t = 1.8$ s with respect to the reference time point $t_{\mathrm{ref}}$. Boxes mark regions 1 and 2. **b,** Recovery from the same data with static 3D primitives, which assume a stationary object. The stationary debris is recovered, but the moving nematode is not. **c,** Regions 1 (top) and 2 (bottom) recovered with dynamic primitives at the reference time $t_{\mathrm{ref}}$ and at $\Delta t = 1.8$ and 3.6 s. Insets, change in refractive index since $t_{\mathrm{ref}}$. **d,** The same regions recovered with the static model, in which the structure of the nematode is lost. Also refer to Supplementary Video S2.

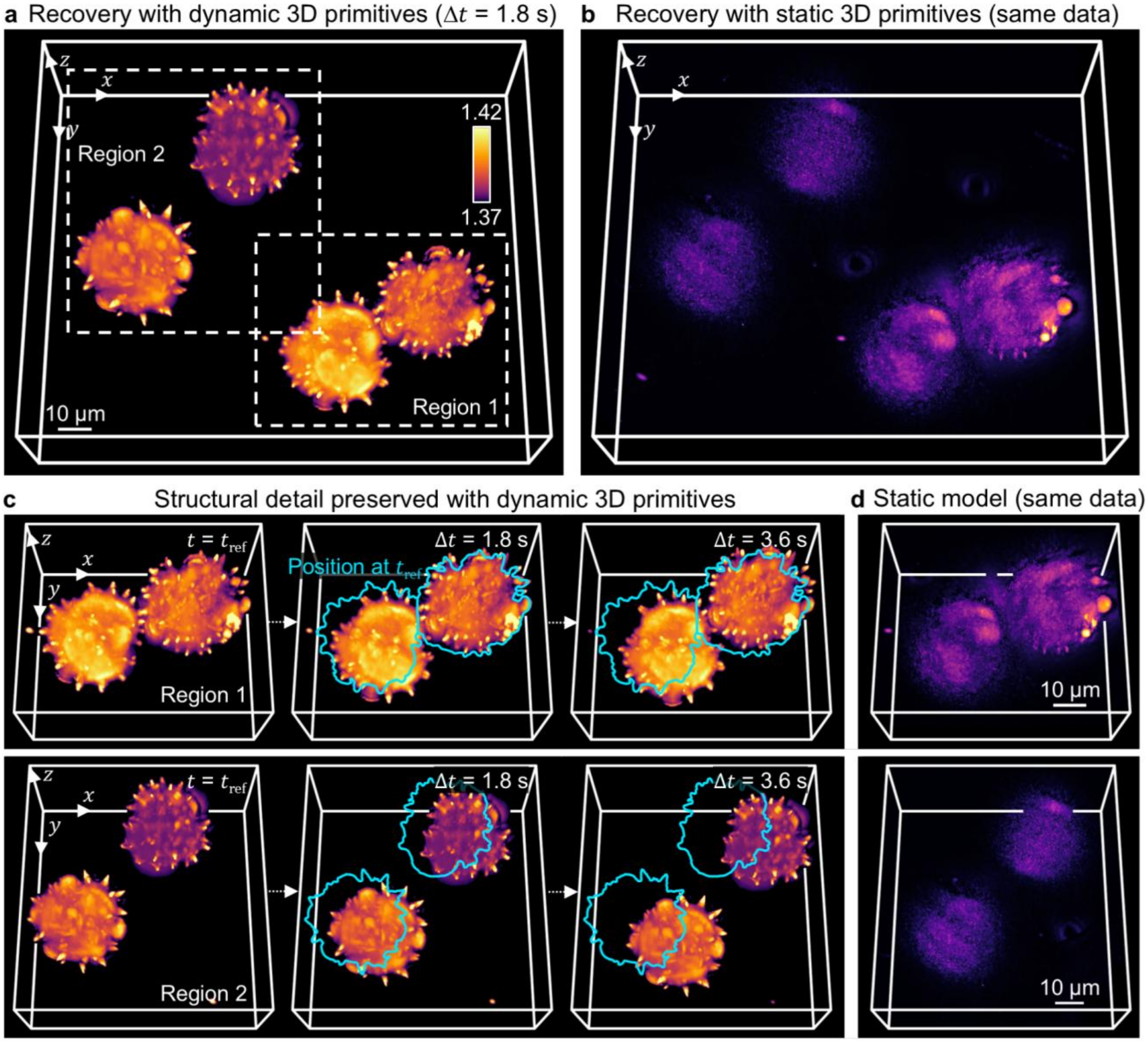

**Extended Data Fig. 5 | Dynamic primitives are required to recover moving and rotating pollen grains.** **a,** Refractive index recovered with dynamic 3D primitives, shown at $\Delta t = 1.8$ s. Dashed boxes mark regions 1 and 2. **b,** Recovery from the same data with static 3D primitives, which assume a stationary object. **c,** Regions 1 (top) and 2 (bottom) recovered with dynamic primitives at the reference time $t_{ref}$ and at $\Delta t = 1.8$ and 3.6 s. Cyan outlines mark the positions of the grains at $t_{ref}$. **d,** The same regions recovered with the static model, in which the grains are blurred and their surface structure is lost. Also refer to Supplementary Video S3.

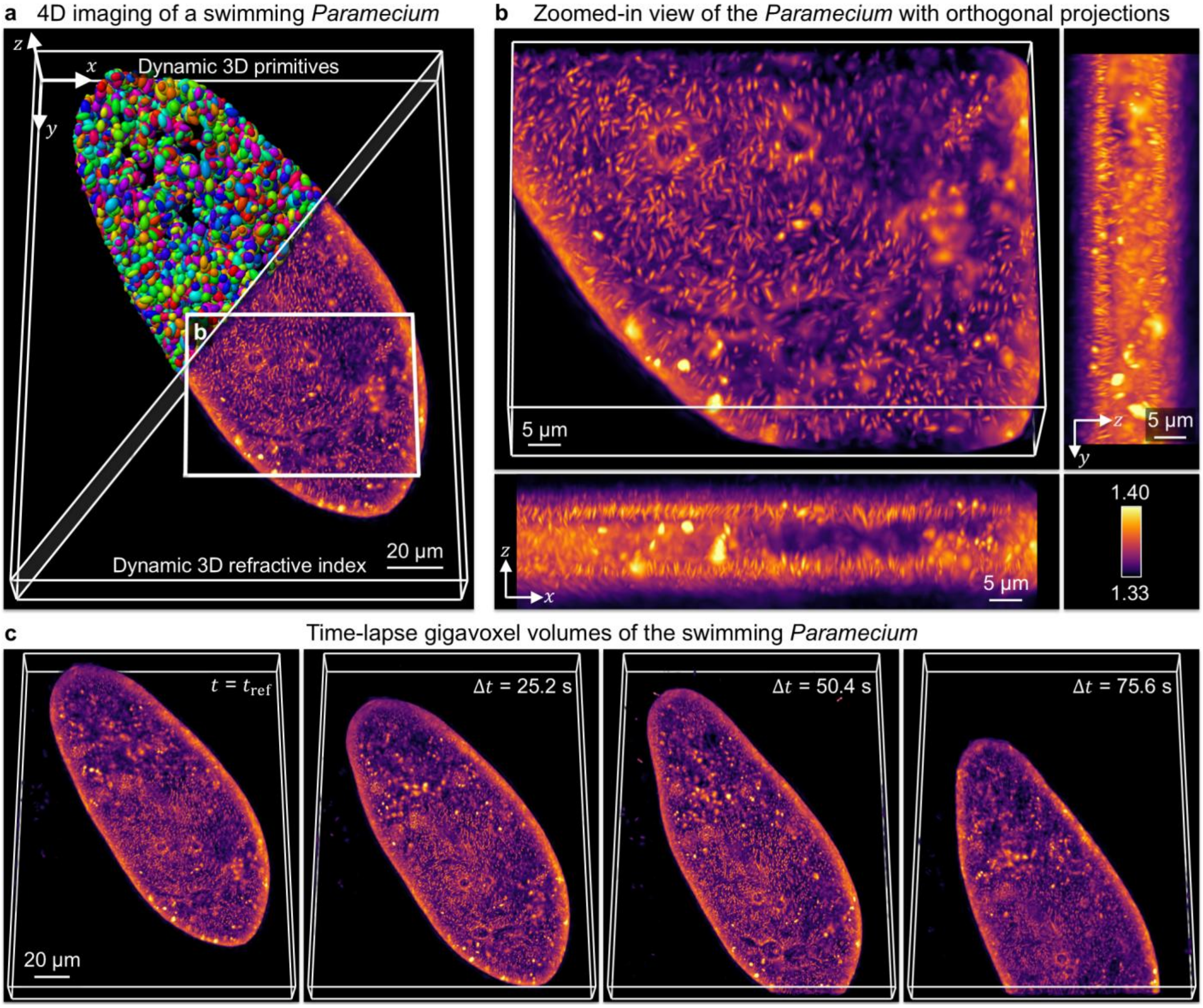

**Extended Data Fig. 6 | 4D imaging of a swimming *Paramecium*. a,** 3D rendering of the *Paramecium*, divided along the diagonal into the dynamic 3D primitives (upper left) and the refractive index (lower right). **b,** Magnified view of the boxed region in **a** with orthogonal (y-z and x-z) projections. **c,** Time-lapse volumes at the reference time $t_{ref}$ and at $\Delta t$ = 25.2, 50.4 and 75.6 s. Also refer to Supplementary Video S4.

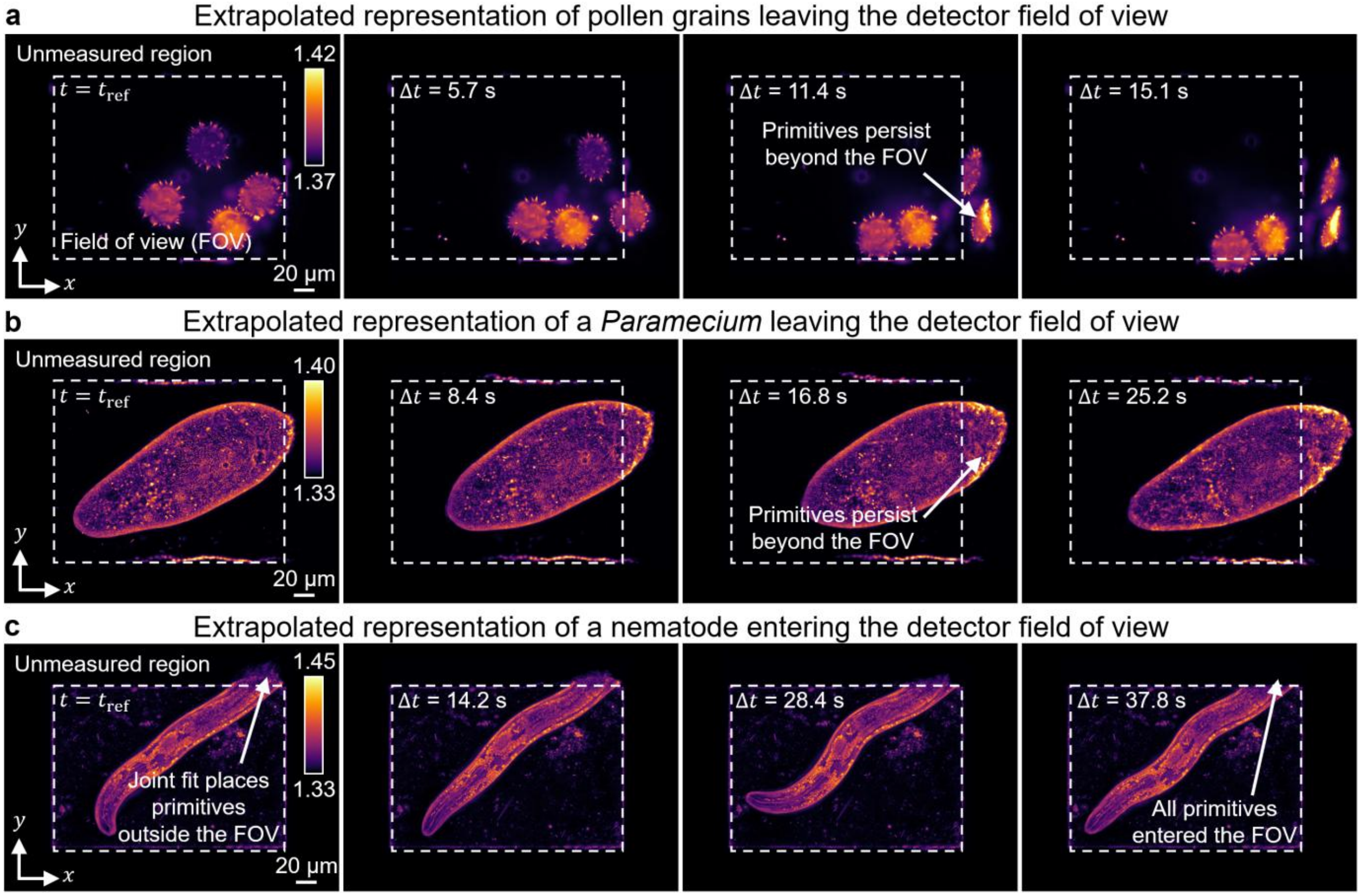

**Extended Data Fig. 7 | Dynamic primitives represent specimens beyond the detector field of view.** Dashed boxes mark the detector field of view (FOV); the region outside is not measured. **a,** Refractive-index renderings of pollen grains leaving the FOV, at the reference time $t_{ref}$ and at $\Delta t$ = 5.7, 11.4 and 15.1 s. The primitives persist after the grains have crossed the edge of the FOV (arrow). **b,** A *Paramecium* leaving the FOV, at $t_{ref}$ and at $\Delta t$ = 8.4, 16.8 and 25.2 s. **c,** A nematode entering the FOV, at $t_{ref}$ and at $\Delta t$ = 14.2, 28.4 and 37.8 s. The joint fit over all frames places primitives outside the FOV at $t_{ref}$ (arrow); by $\Delta t$ = 37.8 s all primitives have entered the FOV.

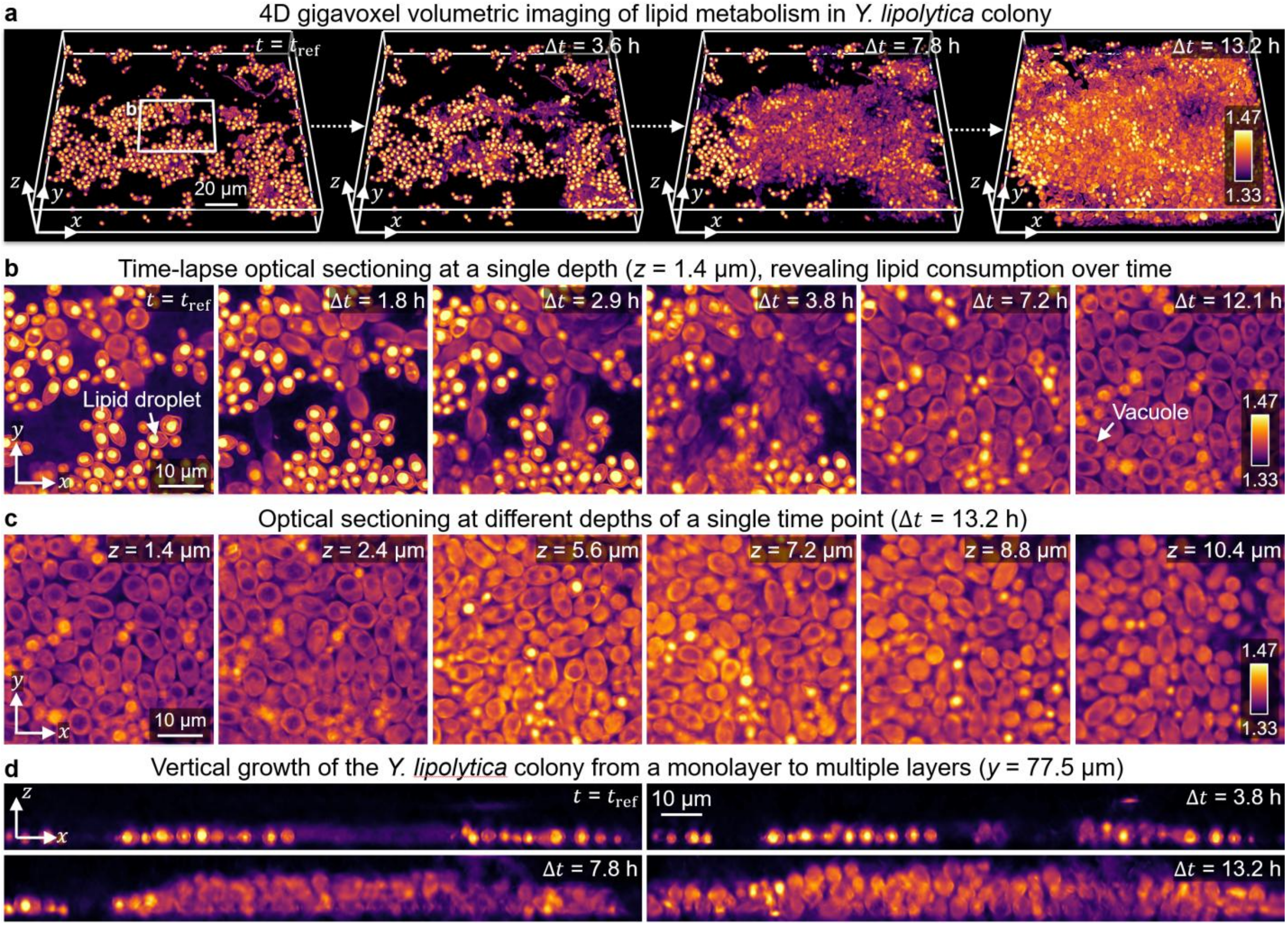

**Extended Data Fig. 8 | 4D imaging of lipid metabolism in a growing *Yarrowia lipolytica* colony.** **a,** 3D refractive-index renderings of the colony at the reference time $t_{ref}$ and at $\Delta t$ = 3.6, 7.8 and 13.2 h. **b,** Lateral sections of the boxed region in **a** at a single depth ($z$ = 1.4 μm) at different time points, revealing the consumption of lipid droplets over time. Arrows mark a lipid droplet (first frame) and a vacuole (last frame). **c,** Lateral sections at different depths of one time point. **d,** Axial sections at $y$ = 77.5 μm at different time points, showing the colony growing from a monolayer to multiple layers.

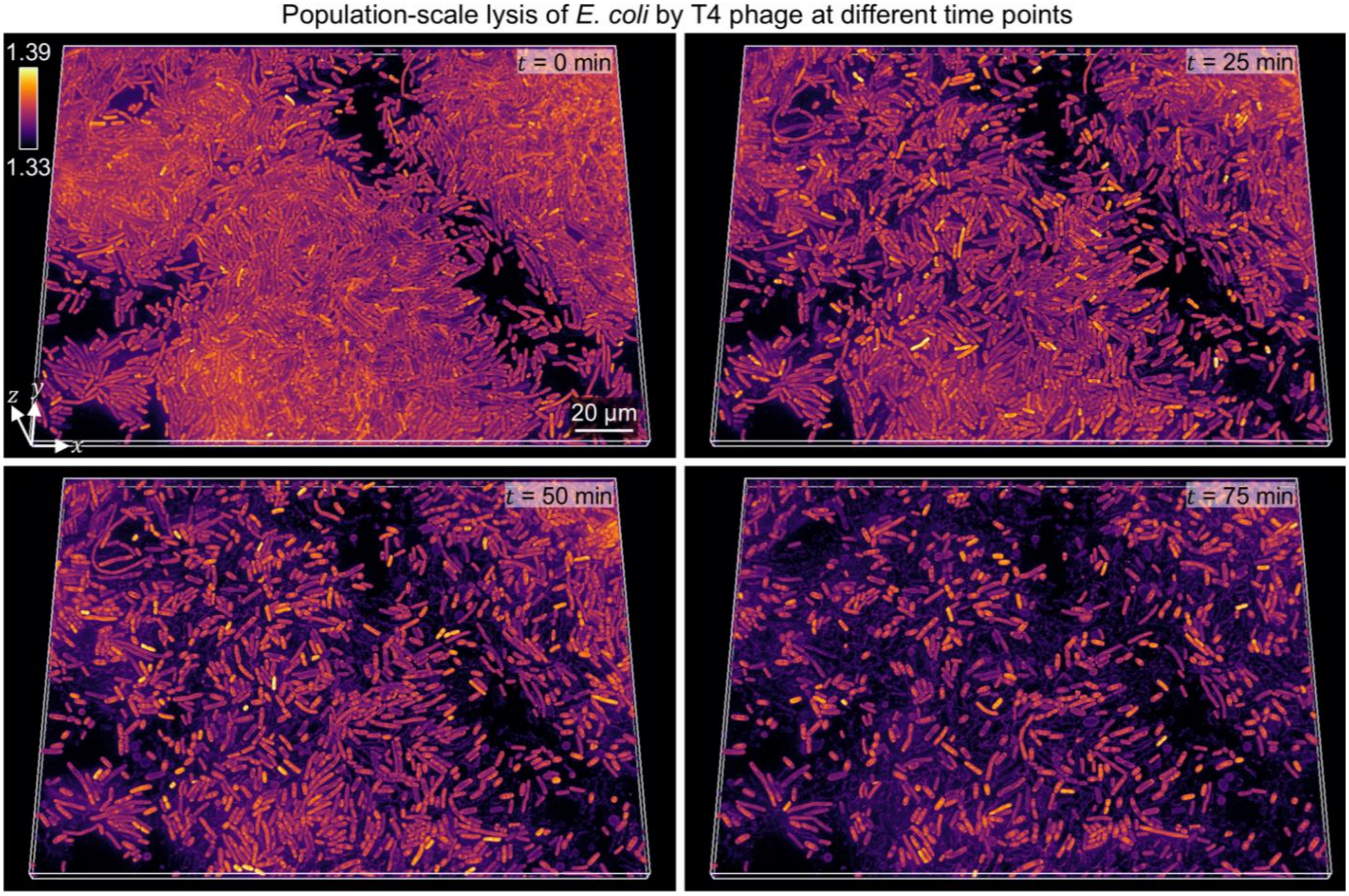

**Extended Data Fig. 9 | Population-scale lysis of *Escherichia coli* by bacteriophage T4.** 3D refractive-index renderings of the full field of view at $t = 0$, 25, 50 and 75 min. The bacteria lyse one after another, and the population thins as the infection proceeds. Also refer to Supplementary Video S5.

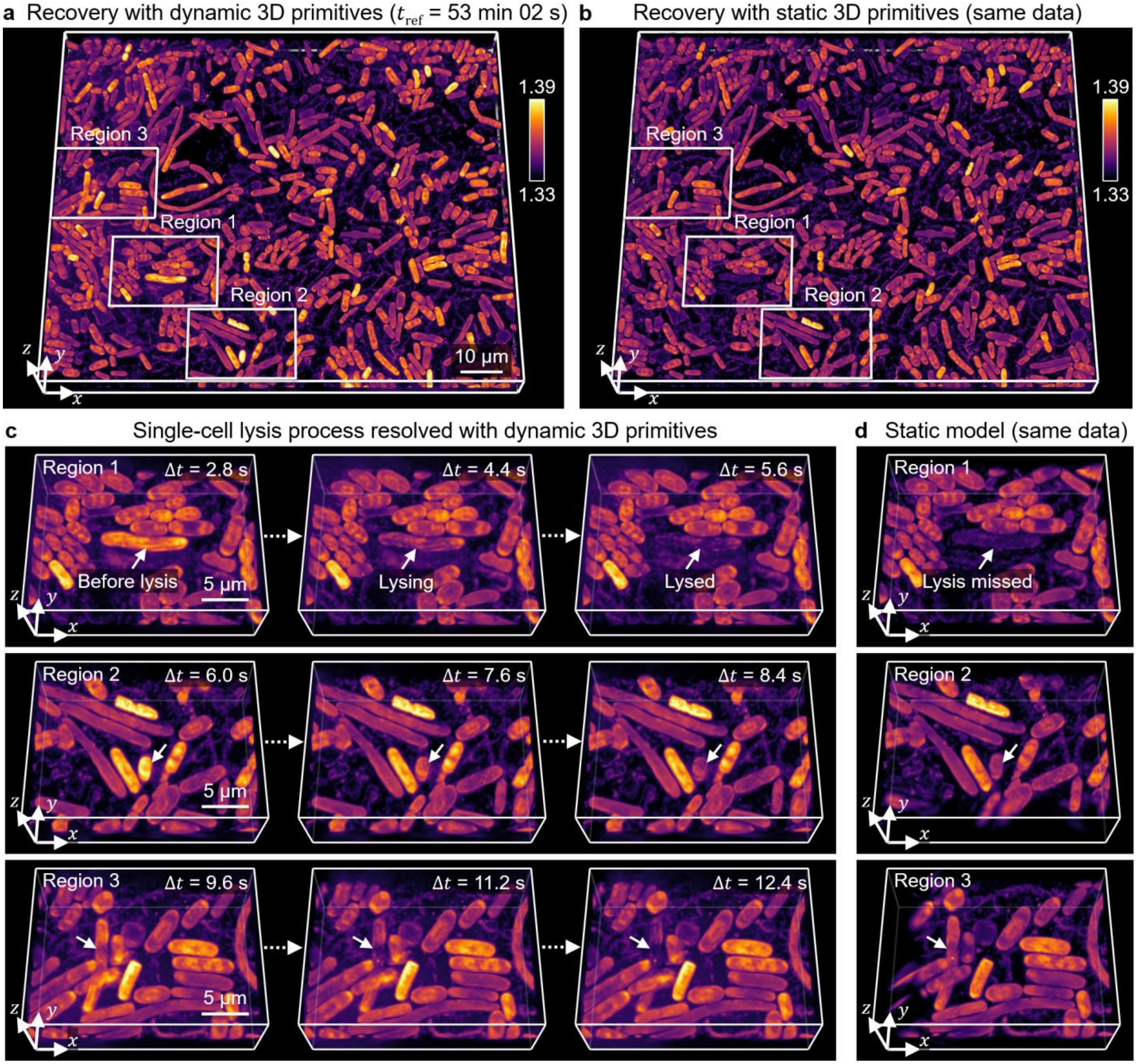

**Extended Data Fig. 10 | Dynamic primitives are required to capture the lysis of single bacteria.** **a,** Refractive index recovered with dynamic 3D primitives at the reference time. **b,** Recovery from the same data with static 3D primitives. **c,** Regions 1–3 recovered with dynamic primitives at three time points each. Arrows mark a cell before, during and after lysis. **d,** The same regions recovered with the static model. Each lysing cell appears in a single state that averages the sequence. It is a faint remnant in region 1, where the cell lyses early, a cell of reduced refractive index in region 2, where it lyses midway, and a nearly intact cell in region 3, where it lyses late. In all three regions the static model misses the process of lysis.